\PassOptionsToPackage{unicode}{hyperref}
\PassOptionsToPackage{hyphens}{url}
\PassOptionsToPackage{dvipsnames,svgnames,x11names}{xcolor}
\documentclass[
  12pt]{article}

\usepackage{amsmath,amssymb}
\usepackage{iftex}
\ifPDFTeX
  \usepackage[T1]{fontenc}
  \usepackage[utf8]{inputenc}
  \usepackage{textcomp}
\else
  \usepackage{unicode-math}
  \defaultfontfeatures{Scale=MatchLowercase}
  \defaultfontfeatures[\rmfamily]{Ligatures=TeX,Scale=1}
\fi
\usepackage{lmodern}
\ifPDFTeX\else  
\fi
\IfFileExists{upquote.sty}{\usepackage{upquote}}{}
\IfFileExists{microtype.sty}{%
  \usepackage[]{microtype}
  \UseMicrotypeSet[protrusion]{basicmath}
}{}
\makeatletter
\@ifundefined{KOMAClassName}{%
  \IfFileExists{parskip.sty}{%
    \usepackage{parskip}
  }{%
    \setlength{\parindent}{0pt}
    \setlength{\parskip}{6pt plus 2pt minus 1pt}}
}{%
  \KOMAoptions{parskip=half}}
\makeatother
\usepackage{xcolor}
\makeatletter
\ifx\paragraph\undefined\else
  \let\oldparagraph\paragraph
  \renewcommand{\paragraph}{
    \@ifstar
      \xxxParagraphStar
      \xxxParagraphNoStar
  }
  \newcommand{\xxxParagraphStar}[1]{\oldparagraph*{#1}\mbox{}}
  \newcommand{\xxxParagraphNoStar}[1]{\oldparagraph{#1}\mbox{}}
\fi
\ifx\subparagraph\undefined\else
  \let\oldsubparagraph\subparagraph
  \renewcommand{\subparagraph}{
    \@ifstar
      \xxxSubParagraphStar
      \xxxSubParagraphNoStar
  }
  \newcommand{\xxxSubParagraphStar}[1]{\oldsubparagraph*{#1}\mbox{}}
  \newcommand{\xxxSubParagraphNoStar}[1]{\oldsubparagraph{#1}\mbox{}}
\fi
\makeatother

\usepackage{longtable,booktabs,array}
\usepackage{calc}
\usepackage{etoolbox}
\makeatletter
\patchcmd\longtable{\par}{\if@noskipsec\mbox{}\fi\par}{}{}
\makeatother
\IfFileExists{footnotehyper.sty}{\usepackage{footnotehyper}}{\usepackage{footnote}}
\makesavenoteenv{longtable}
\usepackage{graphicx}
\makeatletter
\def\maxwidth{\ifdim\Gin@nat@width>\linewidth\linewidth\else\Gin@nat@width\fi}
\def\maxheight{\ifdim\Gin@nat@height>\textheight\textheight\else\Gin@nat@height\fi}
\makeatother
\setkeys{Gin}{width=\maxwidth,height=\maxheight,keepaspectratio}
\makeatletter
\def\fps@figure{htbp}
\makeatother

\makeatletter
\@ifpackageloaded{caption}{}{\usepackage{caption}}
\AtBeginDocument{%
\ifdefined\contentsname
  \renewcommand*\contentsname{Table of contents}
\else
  \newcommand\contentsname{Table of contents}
\fi
\ifdefined\listfigurename
  \renewcommand*\listfigurename{List of Figures}
\else
  \newcommand\listfigurename{List of Figures}
\fi
\ifdefined\listtablename
  \renewcommand*\listtablename{List of Tables}
\else
  \newcommand\listtablename{List of Tables}
\fi
\ifdefined\figurename
  \renewcommand*\figurename{Figure}
\else
  \newcommand\figurename{Figure}
\fi
\ifdefined\tablename
  \renewcommand*\tablename{Table}
\else
  \newcommand\tablename{Table}
\fi
}
\@ifpackageloaded{float}{}{\usepackage{float}}
\usepackage[section]{placeins}
\floatstyle{ruled}
\@ifundefined{c@chapter}{\newfloat{codelisting}{h}{lop}}{\newfloat{codelisting}{h}{lop}[chapter]}
\floatname{codelisting}{Listing}

\makeatother
\makeatletter
\@ifpackageloaded{caption}{}{\usepackage{caption}}
\@ifpackageloaded{subcaption}{}{\usepackage{subcaption}}
\makeatother

\ifLuaTeX
  \usepackage{selnolig}
\fi

\usepackage[authoryear]{natbib}
\setcitestyle{aysep={}}

\usepackage{bookmark}

\IfFileExists{xurl.sty}{\usepackage{xurl}}{}
\hypersetup{
  pdftitle={Data Science with AI in the Browser},
  pdfauthor={},
  pdfkeywords={statistics education, coding assistants, large language models, GitHub Codespaces, containers, reproducible computing},
  colorlinks=true,
  linkcolor={blue},
  filecolor={Maroon},
  citecolor={Blue},
  urlcolor={Blue},
  pdfcreator={LaTeX}}

\hypersetup{pdfauthor={Sophie Zhu; David Kane}}

\newcommand{\code}[1]{\texttt{#1}}

\begin{document}

\def\spacingset#1{\renewcommand{\baselinestretch}%
{#1}\small\normalsize} \spacingset{1}

{
  \begin{center}
    {\LARGE\bf Data Science with AI in the Browser}

    \bigskip
    Sophie Zhu (corresponding author)\\
    Mira Costa High School, Manhattan Beach, California, USA\\
    sophiezhu2028@gmail.com\\
    ORCID: 0009-0004-2403-910X

    \medskip
    David Kane\\
    New College of Florida, Sarasota, Florida, USA\\
    dakane@ncf.edu\\
    ORCID: 0000-0002-6660-3934
  \end{center}
} 

\bigskip
\begin{abstract}\normalsize
Many data science professionals no longer write code. Artificial intelligence (AI) writes code. Teaching students how to use AI is difficult because every student's computer is different. Using remote hardware solves this problem. We describe a data science environment built on GitHub Codespaces and repositories. The Codespaces include Visual Studio Code, R, Quarto, Python, Git, and command-line interfaces for five different AIs. We review how each part of the Codespace is built and how instructors can use our Codespace in their own courses. Our approach provides a standardized, browser-based environment for teaching data science with AI.
\end{abstract}

\noindent%
\vfill

\newpage
\spacingset{1}

\section{Introduction}\label{sec:s1}

``The era of humans writing code is over,'' according to Ryan Dahl, creator of Node.js \citep{Dahl2026}. Spotify co-CEO Gustav Söderström reported that his company's best developers ``have not written a single line of code since December [2025]'' \citep{Soderstrom2026}. This same shift is happening in data science. Wes McKinney declared, ``I basically do not write code anymore'' \citep{McKinney2026}. Hadley Wickham observed that there is currently ``relatively little need to personally type code'' \citep{WickhamLecture2026}. If students will not write code after graduation, they should start practicing with AI now.

Students use many different computers and tablets. On some of these devices, students may be unable to install the software a course requires. Some courses therefore allow students to choose between installing the software locally and using a browser-based service. Consequently, students end up working in different setups, which the instructor must accommodate. \citet{Cetinkaya2018} addressed this problem by arguing that an instructor or department should manage the infrastructure centrally instead of leaving students to install and configure the software themselves.

GitHub Codespaces \citep{GitHubCodespaces} is one way to provide such infrastructure. A Codespace is a virtual development environment hosted in the cloud. Students can connect to a Codespace in their browser and run programs as they would on their own machines. Any device with internet access and a browser can open a Codespace without installing software. In addition, personal GitHub accounts include a monthly free allowance, so students can work in a Codespace at no initial cost.

The problem with Codespaces is that any work is lost once the Codespace is deleted. The solution is GitHub repositories \citep{GitHubRepos}. A repository is a folder tracked by the version control system Git \citep{Git2026}, which records changes to a set of files over time so that specific versions can be recalled. A Codespace created from a repository starts with the files of the repository already inside it. Using GitHub allows students to send their files in the Codespace to their repository. Their work then remains in the GitHub repository after the Codespace is deleted.

Students launch the environment from the public repository \url{https://github.com/PPBDS/codespace-starter}. A Codespace started from it includes the code editor Visual Studio Code (VS Code; \citealp{Microsoft2026}) along with R \citep{RCore2026}, Quarto \citep{Allaire2026}, Python \citep{VanRossum2009}, Git, and five AI command-line interfaces (CLIs). Students keep their work in separate repositories under their own GitHub accounts.

Two files define our Codespaces. The \code{Dockerfile} \citep{Docker2026} is a text file that serves as a recipe for the environment. It lists the software added to a base image, such as the AI CLIs and R packages. The second file, \code{devcontainer.json}, builds on this environment when GitHub creates a Codespace \citep{DevContainers2026}. It specifies, among other things, VS Code's extensions, settings, and startup commands.

When a student creates a Codespace, GitHub starts the environment on one of its virtual machines and connects the student's browser. Every Codespace started from the same repository has the same software and settings. In this article, the term ``environment'' means all the installed software running in a Codespace.

To work with AI, students select a specific AI that they have access to and use its installed CLI, a program they launch from the VS Code terminal. Each CLI sends requests to its vendor's servers, where the actual model runs. The AI can directly read and edit files. Students can then review or undo the changes made by the AI. Instructors who want a different AI CLI can add it to the \code{Dockerfile}.

We review related work in Section~\ref{sec:s2} and show what a student sees in Section~\ref{sec:s3}. Section~\ref{sec:s4} describes how the environment is built. Section~\ref{sec:s5} covers the AI tools and how they work with students. Section~\ref{sec:s6} explains how instructors can use our infrastructure. Section~\ref{sec:s7} concludes.

\section{Literature Review}\label{sec:s2}

Three areas of prior work are relevant: version control, browser-based computing, and AI.

\citet{Bryan2018} observed that data analysis, statistical research, and statistics teaching all produce many files that change frequently during a project and are often shared. She argued that without structured management, a project becomes disorganized, taking away time from the primary work and lowering the quality of the final product. She proposed that data analysts adopt version control from software development in the form of Git and GitHub. Her article showed how to use both in projects written in R and R Markdown.

Version control has since been taught in statistics and data science courses. \citet{Beckman2021} reported on four courses that taught Git at three universities, ranging from a first-year introductory course to master's-level courses. In each, version control was taught as a learning objective and not only used to submit work. \citet{Fiksel2019} used GitHub Classroom \citep{GitHubClassroom}, which gave each student a copy of a template repository, in an introductory computational statistics lab and an advanced computational statistics course. They described the difficulty of installing Git and the initial learning curve for students new to Git and GitHub. GitHub retired GitHub Classroom in August 2026 \citep{GitHubClassroomEnd}.

The second area, browser-based computing, concerns where students run the software. \citet{Cetinkaya2018} discussed infrastructure and toolkit choices for teaching computing across the statistics curriculum. \citet{Dogucu2022} argued that teaching materials should be reproducible. A container runs software in isolation from the rest of the machine and has its own filesystem with everything the software needs. Of the tools Dogucu and Çetinkaya-Rundel reviewed, they judged containers harder to implement and maintain than renv \citep{Ushey2026}, an R package that records the version of each R package a project uses so that the same versions can be reinstalled.

All four courses described by \citet{Beckman2021} required or offered RStudio in the browser, on a university server or RStudio Cloud, and a browser was all a student needed to begin. \citet{Kim2021} rejected RStudio Cloud because it required an account and confined students to using RStudio.

Other courses have used hosted notebooks. \citet{Nelson2020} taught undergraduate AI courses at two universities using Google Colaboratory, a hosted Jupyter notebook service. Their students ran the instructor's shared notebooks on Google's hardware and never configured the packages. Sessions ended after an idle timeout or after 12 hours, and the main risk the authors observed was that the service might be discontinued or become a paid product. \citet{Kim2021} also rejected Colaboratory for their introductory Python and SQL material because it did not offer enough flexibility, particularly for teaching SQL without running Python code. They instead hosted their material on GitHub as Jupyter notebooks, which students opened in a browser through Binder \citep{Binder2018} without downloading anything. Binder builds a container from a configuration file in a repository and opens a notebook interface to it. Sessions are anonymous and disappear when closed \citep{BinderTeam}.

The third area involves studies in education on generative AI coding assistants, programs that write and edit code in response to plain-language requests. \citet{Ellis2023} argued that ChatGPT should be treated as an educational tool. One example they provided was for students to prompt ChatGPT to write R code and then run that code themselves to assess whether it works as intended. \citet{Prather2023} reviewed 71 primary articles, surveyed students and instructors in 20 countries, and interviewed 22 educators who changed their curricula and assessments in response to AI coding assistants, focusing on curriculum, assessment, and ethics. \citet{LopezMiranda2026} studied instructors' perspectives on large language models in data science education and reported that these tools are leading instructors to reconsider both pedagogy and assessment. \citet{Kazemitabaar2023} studied how novice programmers learned with access to an AI code generator, comparing them with a control group. The group with access had a higher completion rate and higher scores during training, did as well as the control group on tasks that required modifying code by hand, and showed no significant difference in a retention test a week later.

GitHub Codespaces has already been used to teach introductory computer science courses. \citet{Malan2024} described moving Harvard's CS50 to Codespaces. The course previously used a university-run cluster, a cloud-based cluster, client-side virtual machines, and the web-based editor AWS Cloud9. In CS50, students' Codespaces are configured with a \code{Dockerfile} and \code{devcontainer.json}, both of which are available in a public GitHub repository. The course's Codespaces configuration has been used by more than 700,000 students and teachers. We use the same service, GitHub Codespaces, for data science. Our environment instead includes R, Quarto, and the AI CLIs, and a separate instruction file tells the AI how to work with students.

\section{A Tour of the Environment}\label{sec:s3}

\begin{figure}[H]
  \centering
  \includegraphics[width=\linewidth,height=0.36\textheight,keepaspectratio]{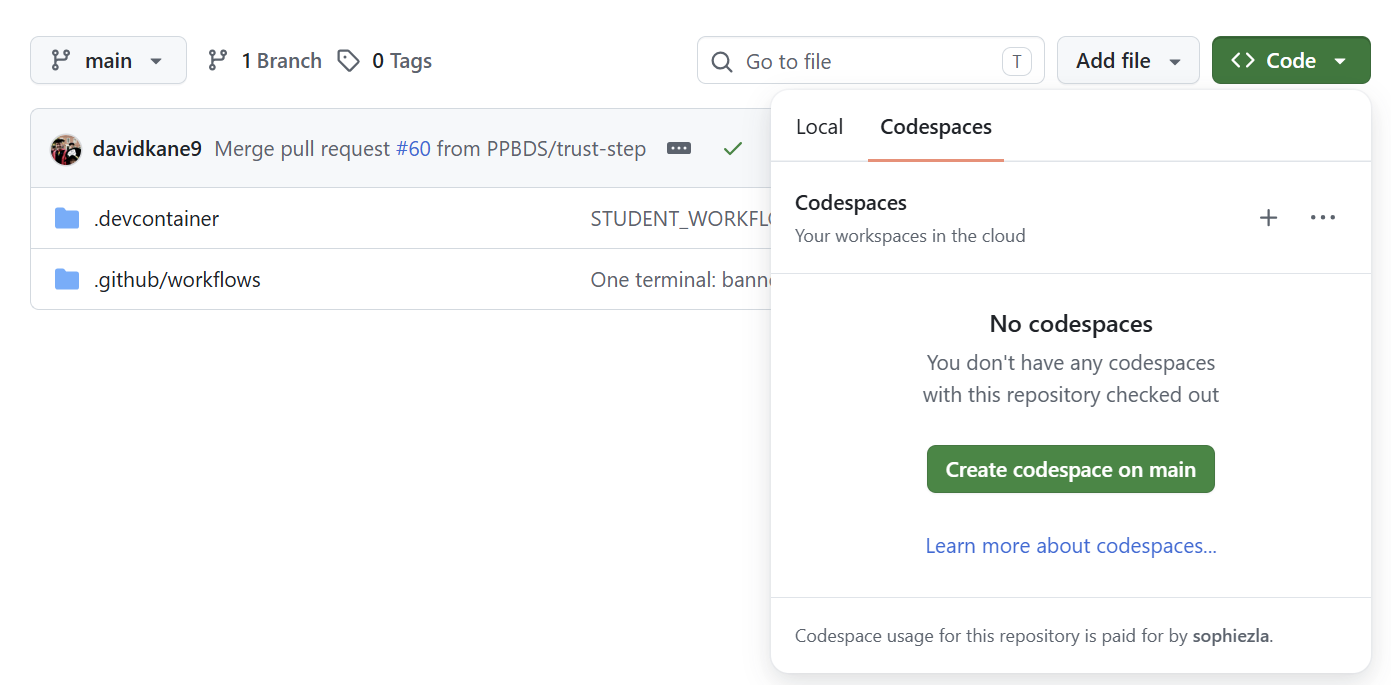}
  \caption{The \code{codespace-starter} repository on GitHub (\url{https://github.com/PPBDS/codespace-starter}) with the ``Codespaces'' tab of the ``Code'' button open. Clicking the ``Create codespace on main'' button starts the environment on GitHub's hardware.}\label{fig:f1}
\end{figure}

A student opens the \code{codespace-starter} repository on GitHub, clicks the ``Code'' button, and selects ``Create codespace on main.'' Figure~\ref{fig:f1} shows this menu and the account that pays for the compute of the Codespace. The screenshots and descriptions in this article correspond to the \code{codespace-starter} repository as of 5 October 2026, with version 1.1.8 of our image, a complete filesystem with all the software already installed (Section~\ref{sec:s4}).

\begin{figure}[H]
  \centering
  \includegraphics[width=0.65\linewidth,height=0.36\textheight,keepaspectratio]{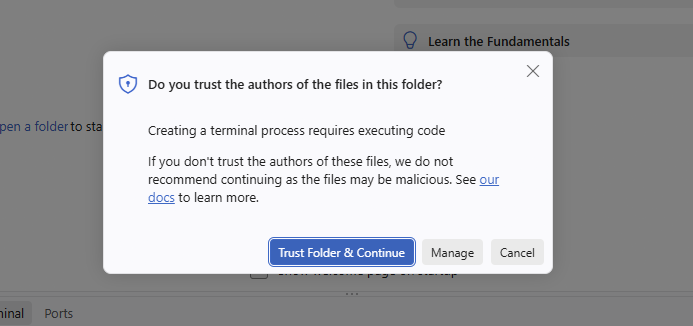}
  \caption{The prompt that appears the first time VS Code opens the Codespace. The terminal starts only after the student clicks ``Trust Folder \& Continue.''}\label{fig:f2}
\end{figure}

VS Code then opens in a browser tab and shows the prompt in Figure~\ref{fig:f2}, which asks the student to confirm that he trusts the authors of the files. The student then clicks ``Trust Folder \& Continue.''

\begin{figure}[H]
  \centering
  \includegraphics[width=\linewidth,height=0.36\textheight,keepaspectratio]{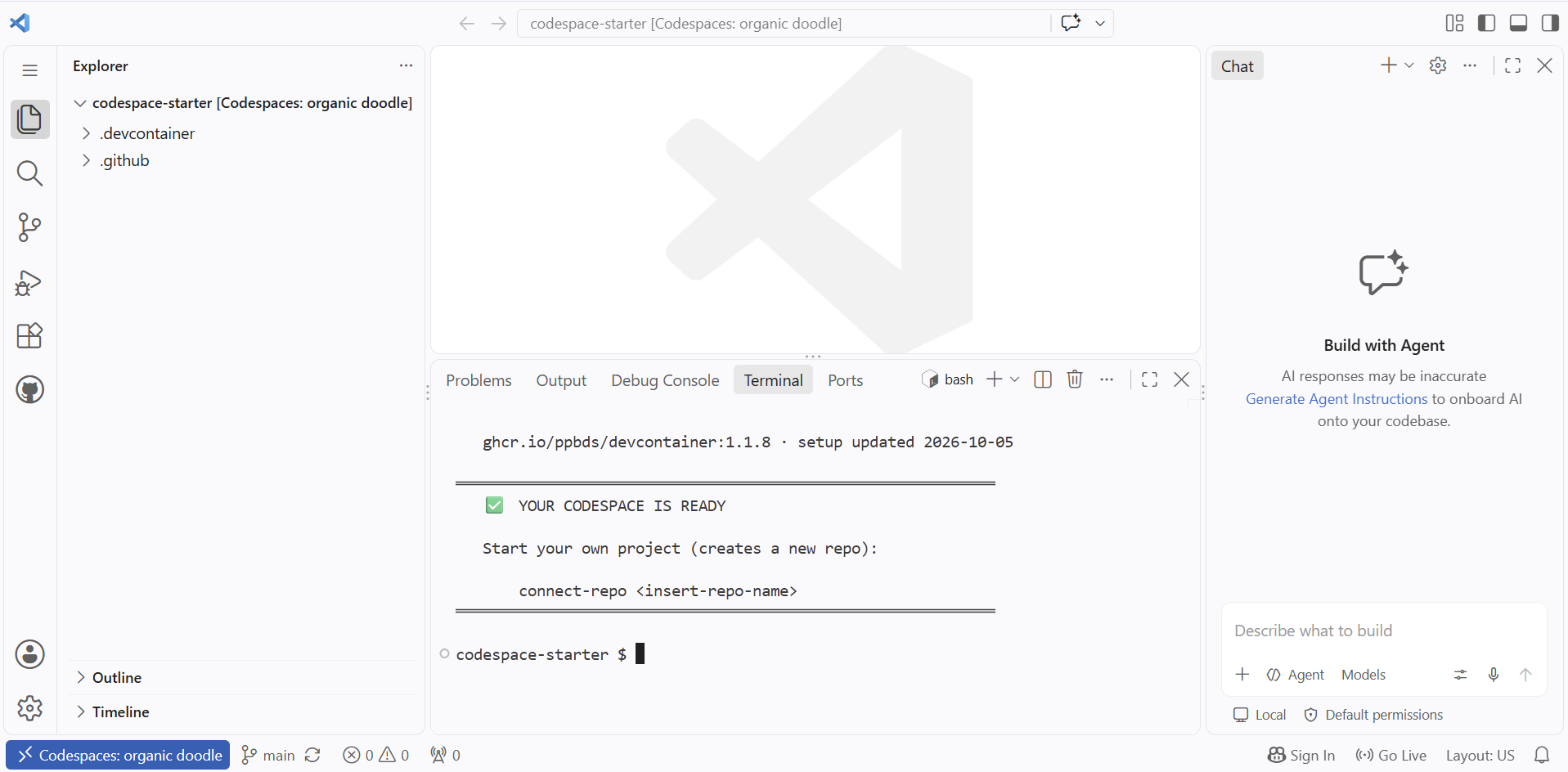}
  \caption{VS Code in the browser after the Codespace has started. The Explorer lists the \code{.devcontainer} and \code{.github} folders of \code{codespace-starter}. The terminal shows the welcome banner along with the instruction for the next command to run, \code{connect-repo}. The GitHub Copilot chat panel is shown on the right.}\label{fig:f3}
\end{figure}

Figure~\ref{fig:f3} shows the full VS Code workspace that the browser tab displays once the Codespace is ready. The Explorer is on the left, showing the files in the folder that is currently open. The editor area is in the middle, and the terminal panel, across the bottom, shows printed instructions. The chat panel on the right belongs to GitHub Copilot, an AI that GitHub provides in VS Code. An extension in the image closes the Welcome tab, causing the editor area to start out empty so that students first focus on the terminal and its instructions.

VS Code runs in the browser and provides the Explorer, an integrated terminal, the Source Control view, extensions, and settings configured in \code{devcontainer.json}. Because it is a web application, it depends on the browser more than on the device. Students can use it just as well on a Chromebook as on a laptop. In our testing, VS Code worked in Chrome and Edge. Safari displayed some panels in the wrong place.

\begin{figure}[H]
  \centering
  \includegraphics[width=\linewidth,height=0.36\textheight,keepaspectratio]{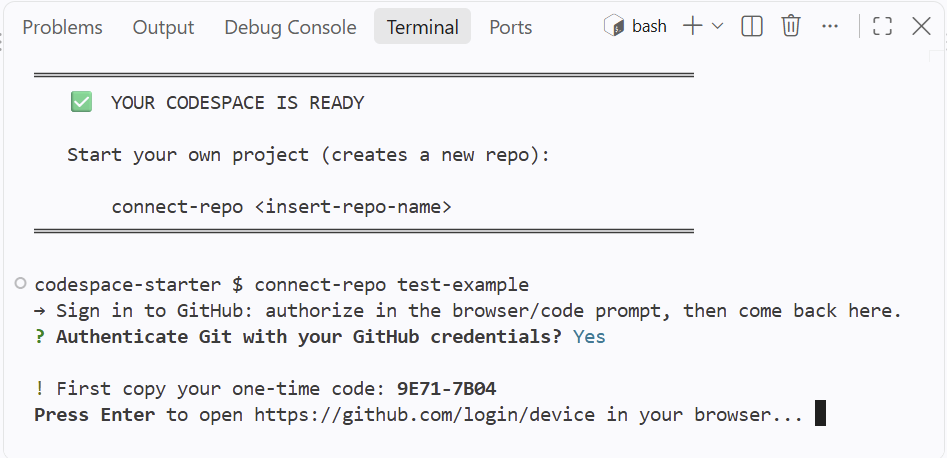}
  \caption{\code{connect-repo} run with the repository \code{test-example}. The command prompts the student to sign in to GitHub and prints a one-time code.}\label{fig:f4}
\end{figure}

Students cannot push changes to \code{codespace-starter}, which belongs to the course. To push is to upload changes recorded in Git from the Codespace to a repository on GitHub. Students keep their work in their own GitHub repositories. In the Codespace, they run \code{connect-repo} with the name of the repository that they want to use for their work. The first time the command is run in a new Codespace, it prompts them to sign in to GitHub and prints a one-time code, as Figure~\ref{fig:f4} shows. When they press Enter, the GitHub device sign-in page opens in a new browser tab.

\begin{figure}[H]
  \centering
  \includegraphics[width=0.7\linewidth,height=0.36\textheight,keepaspectratio]{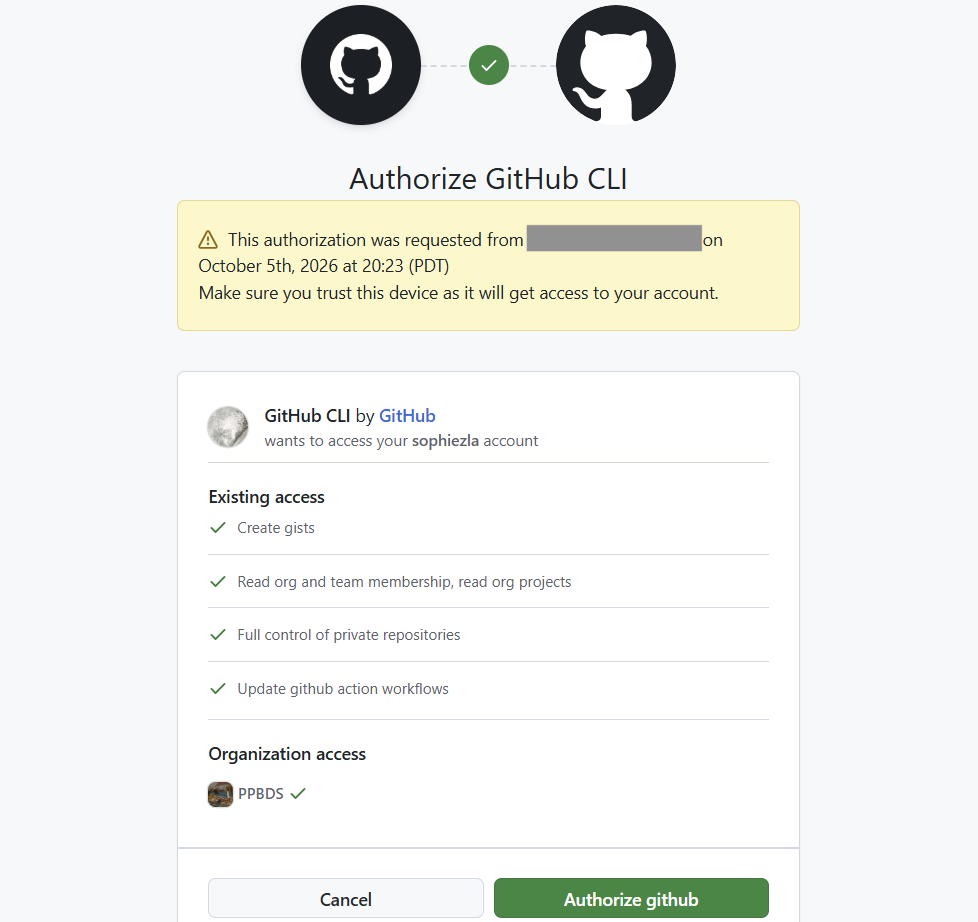}
  \caption{GitHub's page for authorizing the GitHub CLI. Under ``Existing access,'' the list shows what the GitHub CLI can do with the account.}\label{fig:f5}
\end{figure}

In the new tab, students enter the code and authorize the GitHub CLI, which is the program that \code{connect-repo} uses to access GitHub. The authorization page in Figure~\ref{fig:f5} lists the permissions that the GitHub CLI will have on their GitHub accounts, including full control of their private repositories. After they authorize it, GitHub issues the GitHub CLI an access token, a credential that lets the CLI act on the account. The token is saved in the Codespace.

\begin{figure}[H]
  \centering
  \includegraphics[width=\linewidth,height=0.36\textheight,keepaspectratio]{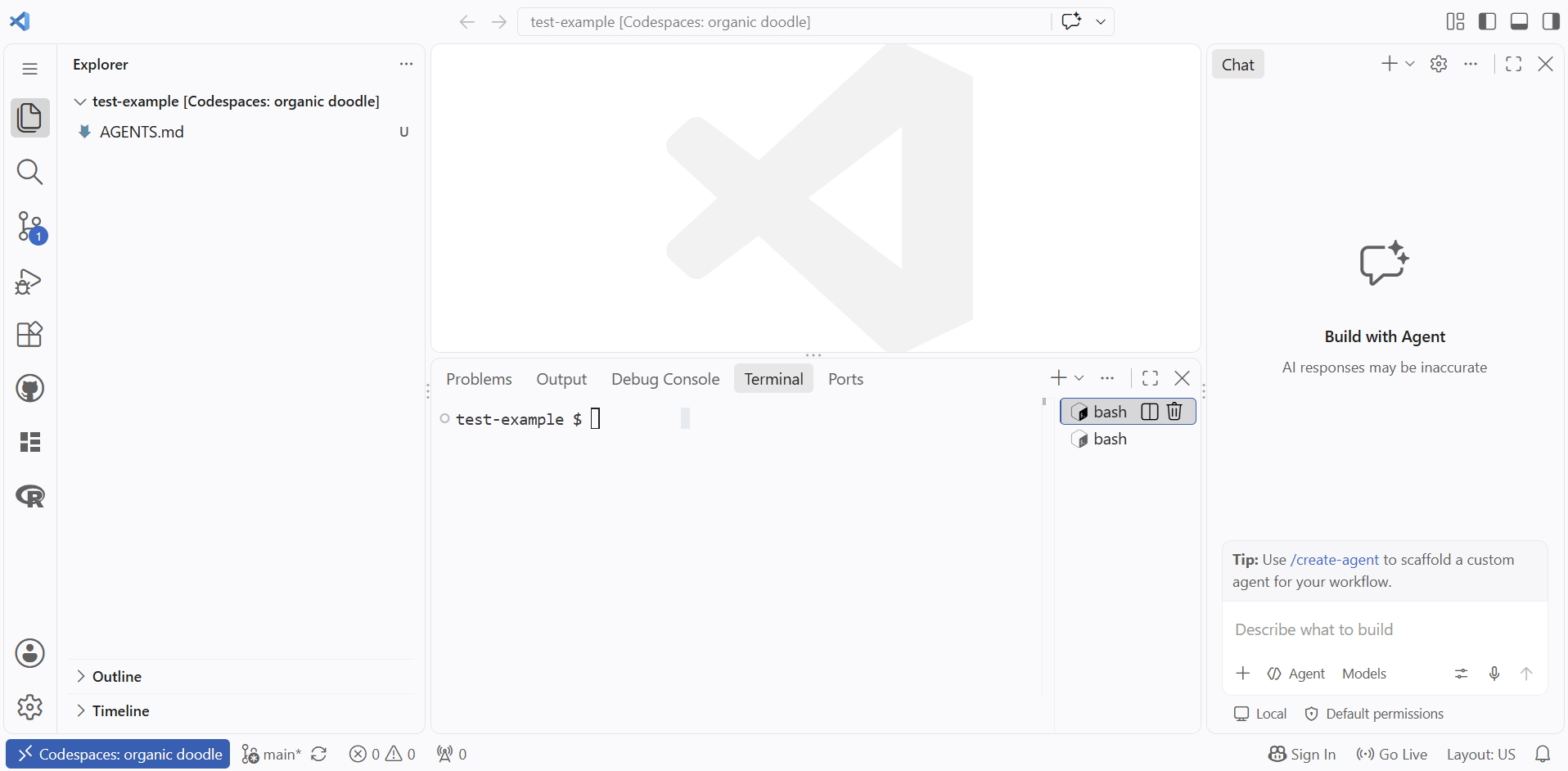}
  \caption{The student's repository, named \code{test-example} in this case, open as the workspace after running \code{connect-repo}. The Explorer on the left lists the copied \code{AGENTS.md}, marked ``U'' because it is not yet tracked by Git.}\label{fig:f6}
\end{figure}

If the repository already exists in the account, the command clones it, that is, copies it into the Codespace. Otherwise, it creates a new public repository with that name. The command then copies \code{AGENTS.md}, an instruction file for the AI, from the \code{.devcontainer} directory into the repository folder. Finally, it opens the repository as the VS Code workspace shown in Figure~\ref{fig:f6}. VS Code prompts the student to trust the new folder again.

\begin{figure}[H]
  \centering
  \includegraphics[width=0.75\linewidth,height=0.36\textheight,keepaspectratio]{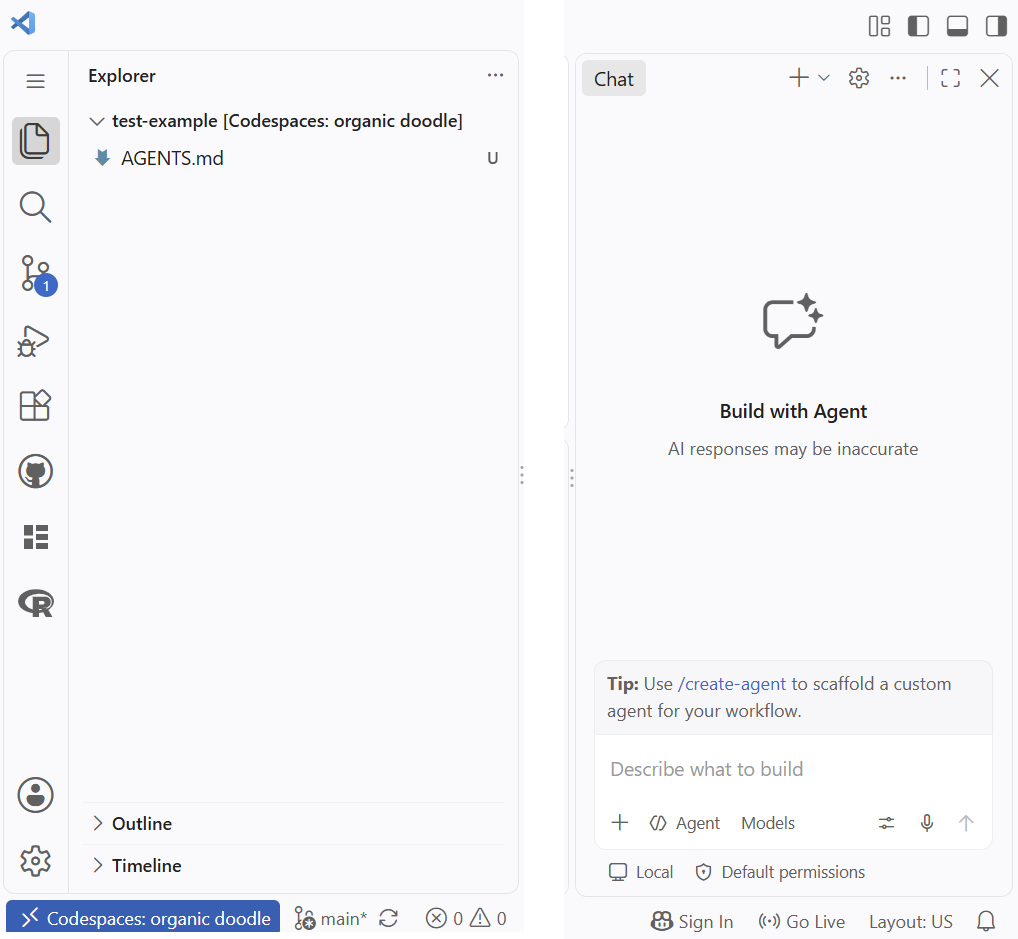}
  \caption{A close-up view of two parts of VS Code. The left part is the activity bar, with extension icons near the bottom. The right part is the GitHub Copilot chat panel.}\label{fig:f7}
\end{figure}

Figure~\ref{fig:f7} shows two parts of VS Code up close. On the left, the activity bar switches the panel shown beside it. Below the menu icon, the first five icons open the Explorer, Search, Source Control, Run and Debug, and Extensions. In the GitHub Copilot chat panel on the right, students make plain-language requests, which GitHub Copilot can carry out by running commands and editing files. Students can use the ``Models'' menu to choose which model answers their requests.

\begin{figure}[H]
  \centering
  \includegraphics[width=0.8\linewidth,height=0.36\textheight,keepaspectratio]{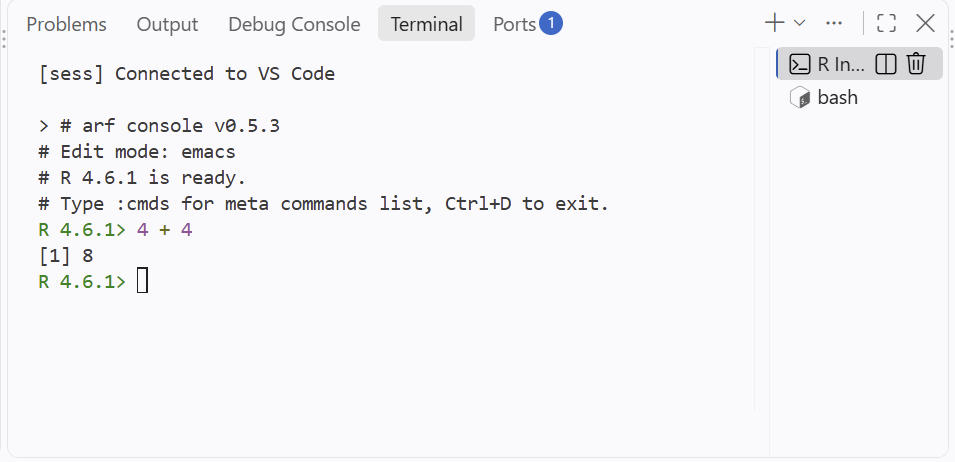}
  \caption{An R session in the terminal panel. The console, arf, reports the version of R as 4.6.1 and prints the result of the expression \code{4 + 4} that the student typed. The list on the right shows both the R session and an active \code{bash} terminal.}\label{fig:f8}
\end{figure}

From here, students work as they would on their own computers, writing code in VS Code and running it in the terminal. VS Code's R extension runs R in the terminal session shown in Figure~\ref{fig:f8}, where students can type code and see the output.

\begin{figure}[H]
  \centering
  \includegraphics[width=\linewidth,height=0.36\textheight,keepaspectratio]{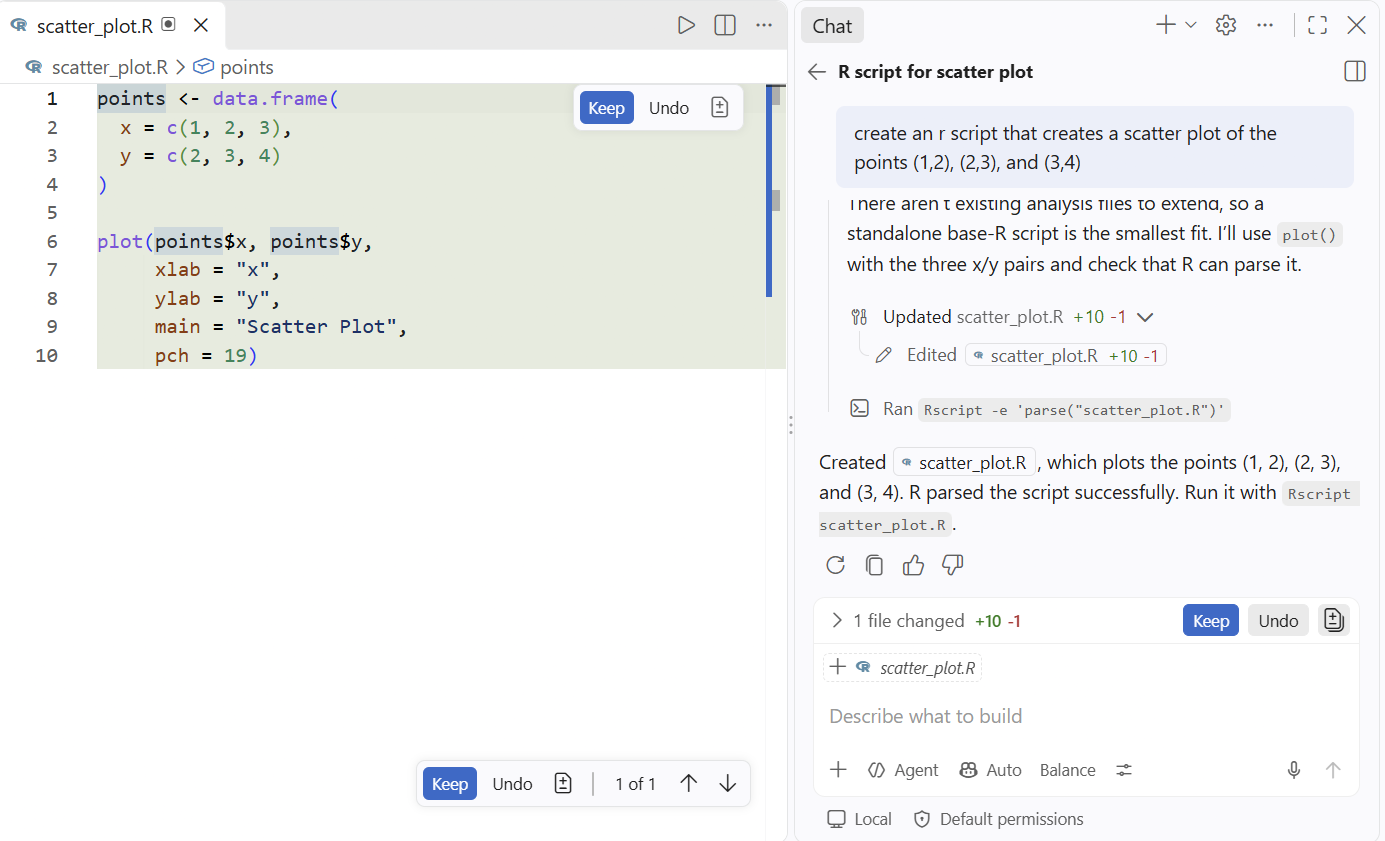}
  \caption{GitHub Copilot's reply in the chat panel and the script it wrote in VS Code. Lines added by the AI are highlighted. ``Keep'' and ``Undo'' buttons are present in both locations.}\label{fig:f9}
\end{figure}

Figure~\ref{fig:f9} shows the student asking GitHub Copilot for an R script that creates a scatter plot of three points given in the request. GitHub Copilot writes \code{scatter\_plot.R} and checks whether R can parse it. VS Code highlights the lines that the AI added. The student can keep the changes or undo them.

\begin{figure}[H]
  \centering
  \includegraphics[width=\linewidth,height=0.36\textheight,keepaspectratio]{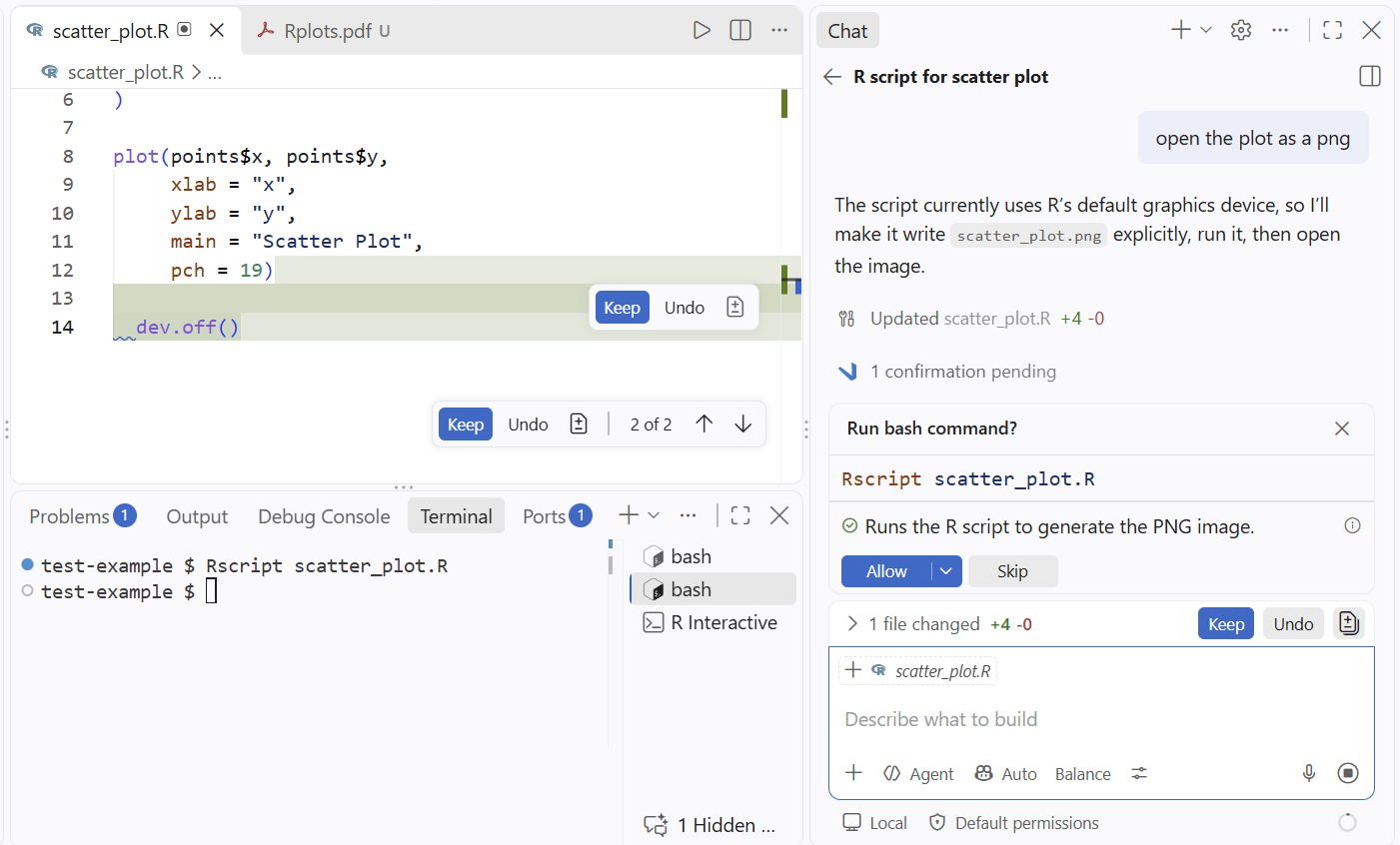}
  \caption{GitHub Copilot asks before running \code{Rscript scatter\_plot.R} in the terminal. The student can click ``Allow'' or ``Skip'' to proceed.}\label{fig:f10}
\end{figure}

\begin{figure}[H]
  \centering
  \includegraphics[width=\linewidth,height=0.36\textheight,keepaspectratio]{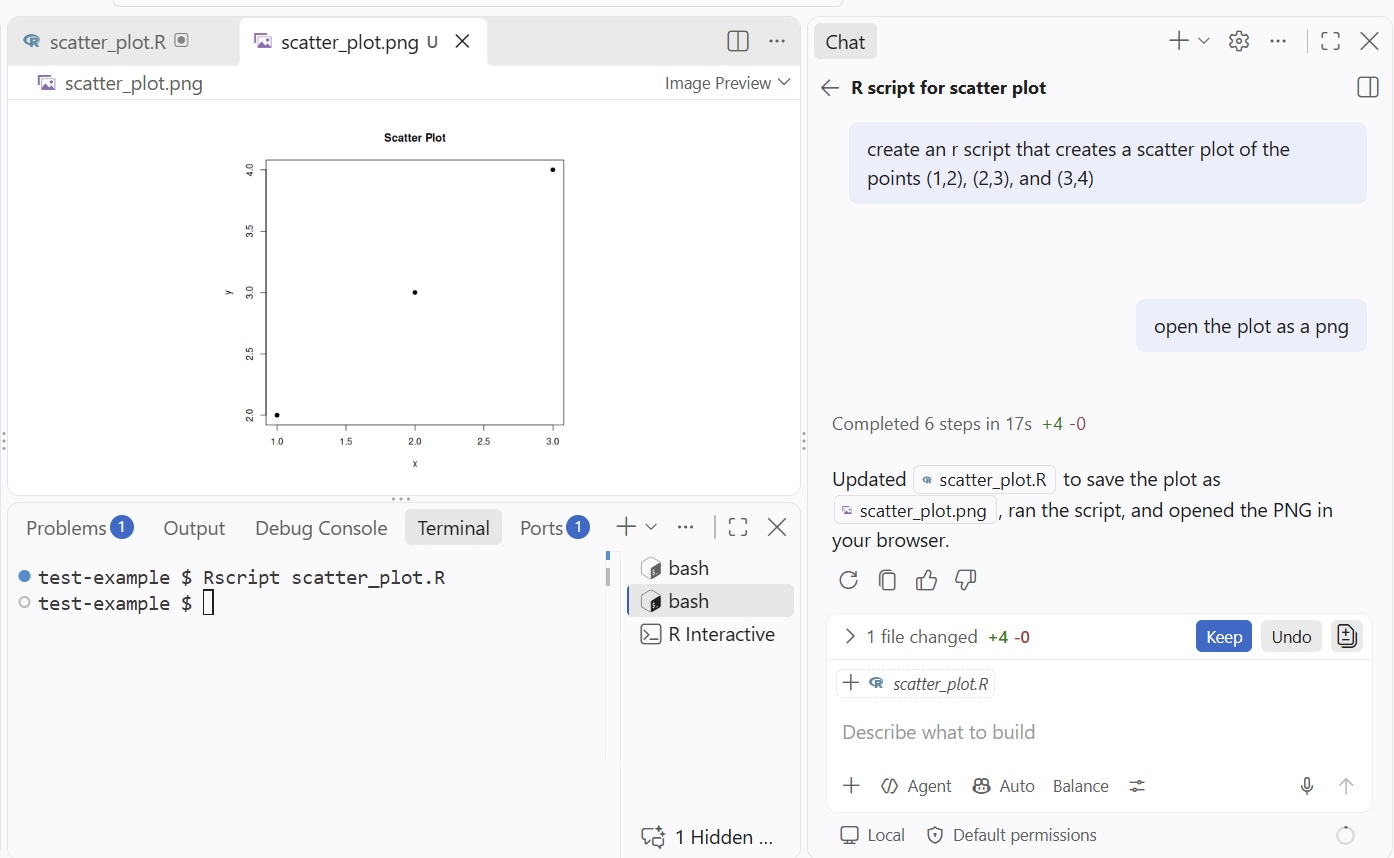}
  \caption{The plot open in VS Code after the script runs. GitHub Copilot summarizes the changes in the chat panel.}\label{fig:f11}
\end{figure}

The student then asks GitHub Copilot to open the plot as a PNG file. The AI adds lines that save the plot to a file and asks the student for permission before running the script in the terminal, as Figure~\ref{fig:f10} shows. After the student clicks ``Allow,'' R creates the file \code{scatter\_plot.png}, which Figure~\ref{fig:f11} shows open in VS Code.

\begin{figure}[H]
  \centering
  \includegraphics[width=\linewidth,height=0.36\textheight,keepaspectratio]{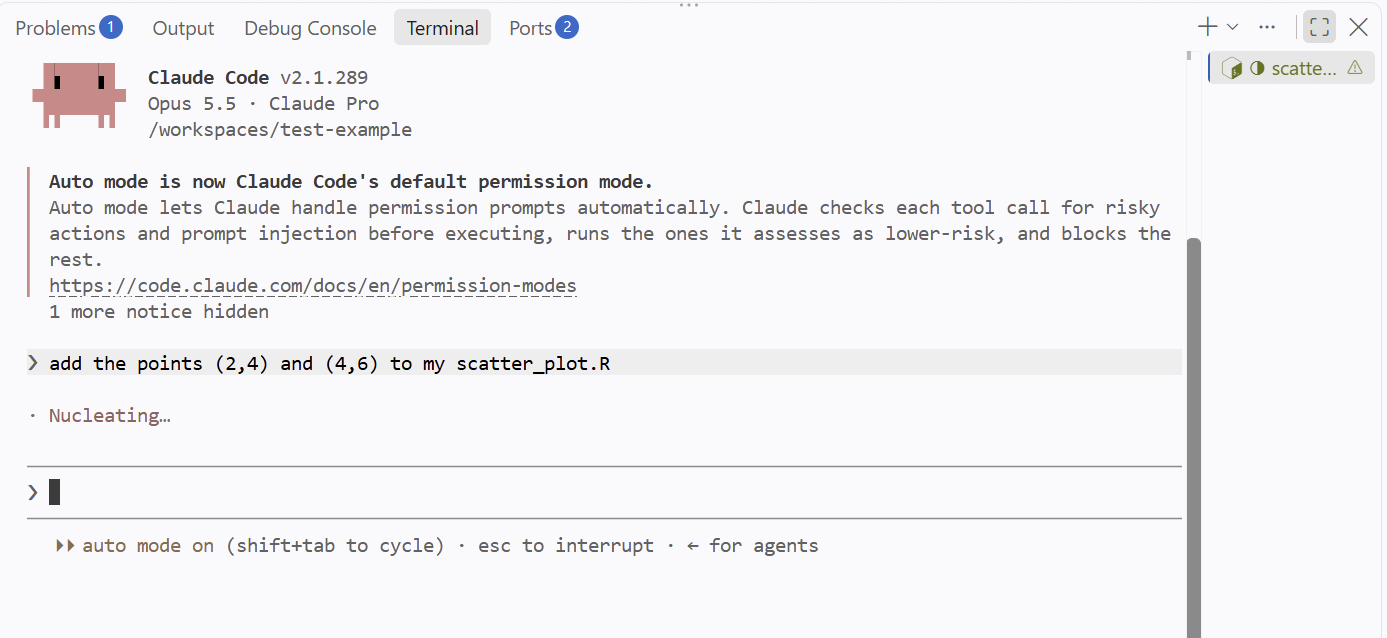}
  \caption{Claude Code in the terminal panel with the student's request to add two points to \code{scatter\_plot.R}. The line below the input box indicates that auto mode is on.}\label{fig:f12}
\end{figure}

The five AI CLIs run in the terminal instead. The student starts one by typing its command: \code{claude}, \code{codex}, \code{agy}, \code{grok}, or \code{aider}. Figure~\ref{fig:f12} shows Claude Code \citep{Anthropic2026} after the student has signed in and asked it to add two points to the same script that GitHub Copilot created above. In this case, Claude Code is set to auto mode, where it runs the commands that it judges to be low-risk without asking.

\begin{figure}[H]
  \centering
  \includegraphics[width=\linewidth,height=0.36\textheight,keepaspectratio]{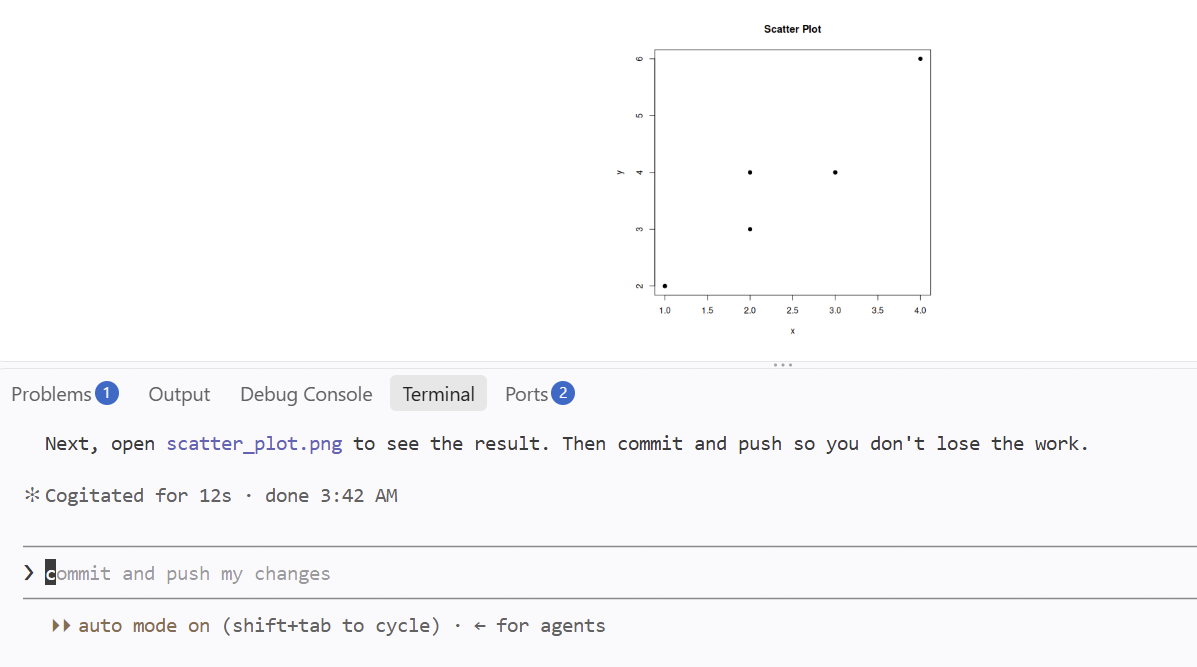}
  \caption{The redrawn plot with five points and the end of Claude Code's transcript below it. Claude Code suggests, in faint text, a possible next request to commit and push the changes.}\label{fig:f13}
\end{figure}

Claude Code edits the two vectors in the script and runs it again. As it works, it displays a transcript of its actions in the terminal. Afterward, it suggests that the student open the plot and then commit and push the changes. Git saves each change to a repository as a commit, which it identifies by a long string of letters and digits called a hash. Figure~\ref{fig:f13} shows the redrawn plot and the end of the transcript.

\begin{figure}[H]
  \centering
  \includegraphics[width=\linewidth,height=0.36\textheight,keepaspectratio]{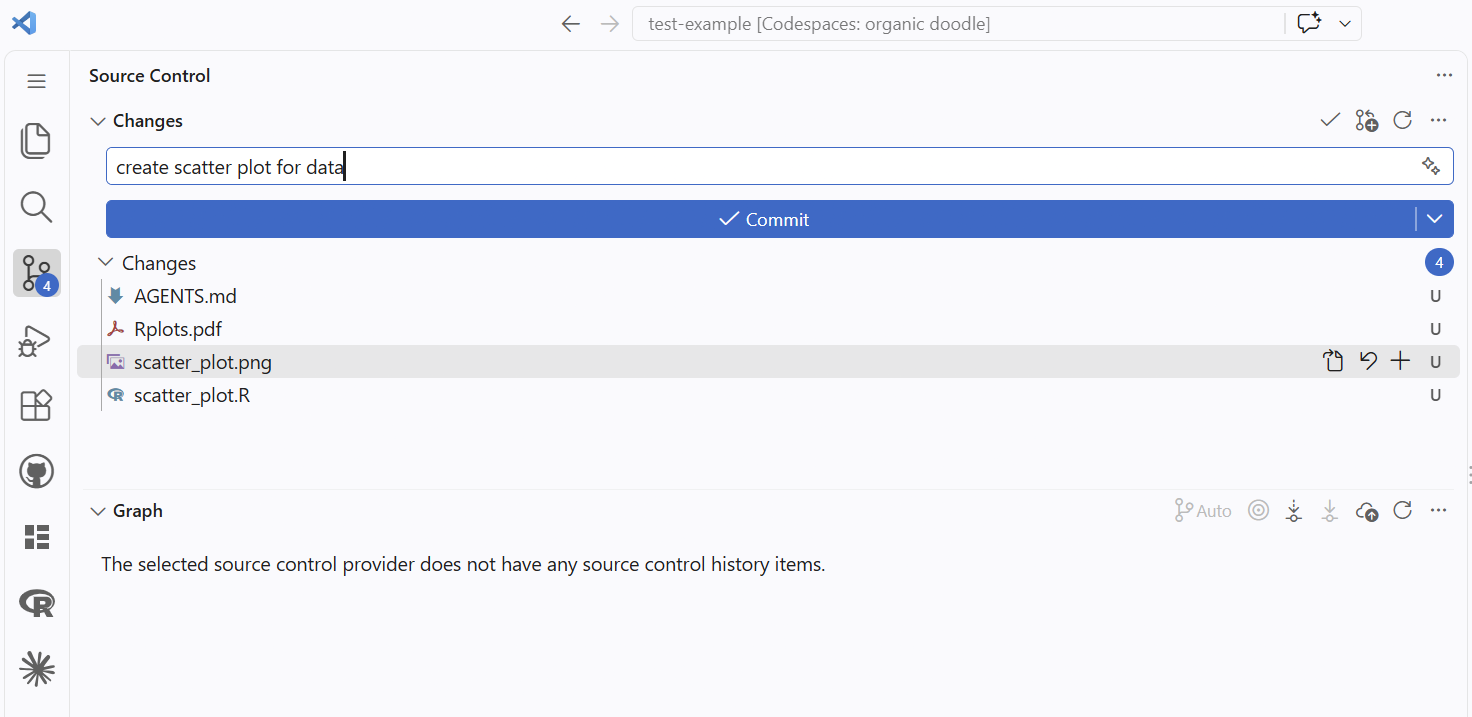}
  \caption{The Source Control view before the first commit. The four new files, including \code{AGENTS.md} and the script and plots created by the AI, are listed below the commit message.}\label{fig:f14}
\end{figure}

Students commit and push from the Source Control view, which opens from the activity bar and lists changes since the last commit. Figure~\ref{fig:f14} shows this view before the first commit.

\section{Building the Environment}\label{sec:s4}

Two files define our environment. The \code{Dockerfile} holds the instructions that produce our image with all the software installed. \code{devcontainer.json} tells GitHub how to create a Codespace from that image. Each file lives in one of the two repositories we maintain. The \code{Dockerfile} is in \code{PPBDS/devcontainers}. \code{devcontainer.json} is in \code{codespace-starter}, the repository from which students launch Codespaces.

Our environment runs in a container. As Section~\ref{sec:s2} described, a container runs software in isolation from the rest of the machine and has its own filesystem with everything the software needs. We create ours with Docker \citep{Docker2026}, a tool for building and running containers. \citet{Boettiger2017} introduced the Rocker project, which publishes ready-made containers for R users. They showed how containers let an R analysis run with the same software on different machines.

\begin{figure}[H]
  \centering
  \includegraphics[height=0.45\textheight]{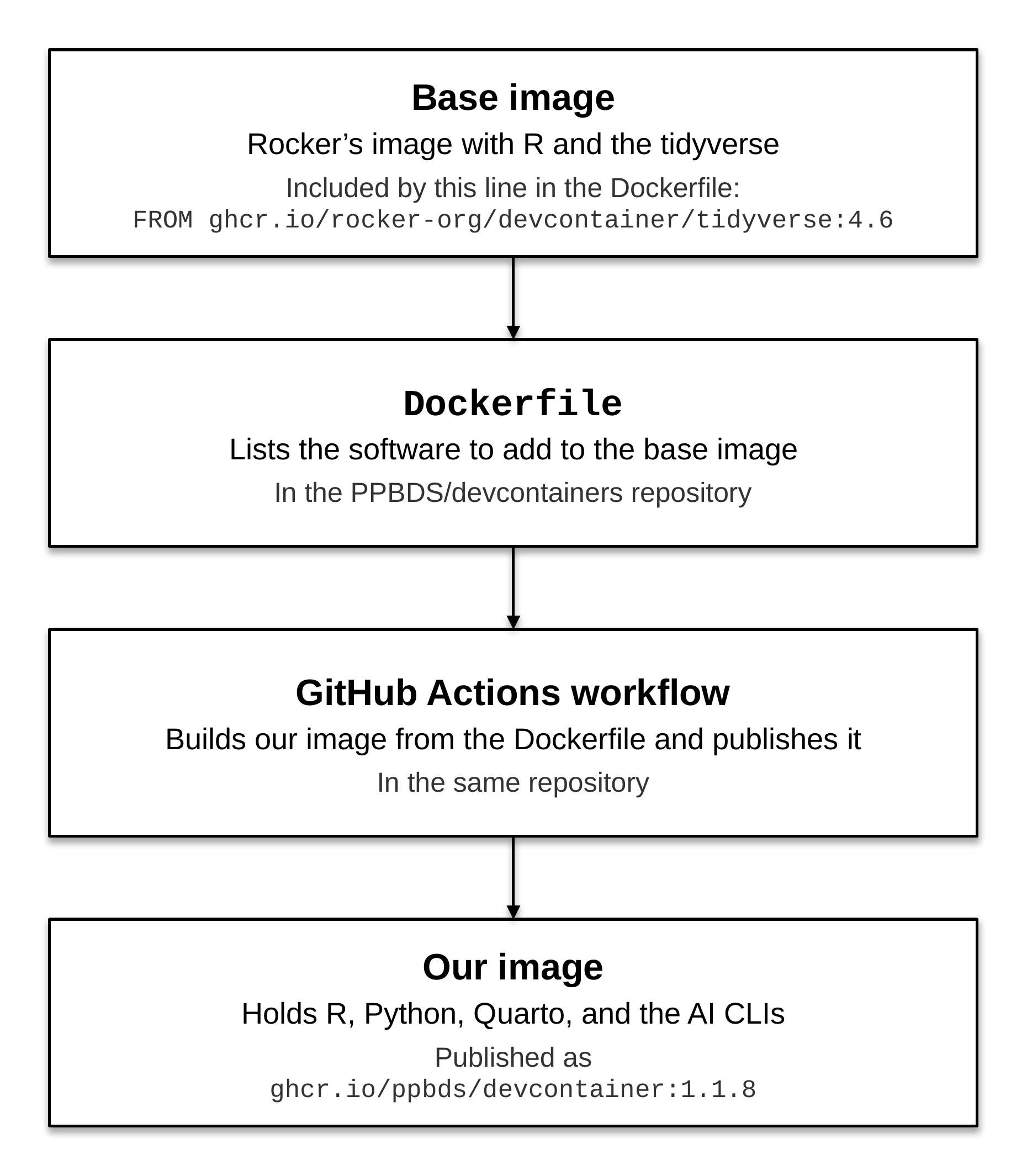}
  \caption{How our image is built. The \code{Dockerfile} in \code{PPBDS/devcontainers} starts from Rocker's base image with R and the tidyverse. A GitHub Actions workflow, an automated process in the same repository, builds our image and publishes it to the GitHub Container Registry. The Data Availability Statement links to the version described in this article.}\label{fig:f15}
\end{figure}

An image holds a complete filesystem with the software already installed. Each container's filesystem comes from an image. Running an image starts a new container. An image cannot be changed, so deleting a container leaves its image intact. Any number of containers can start from one image, each in the same state. Our \code{Dockerfile} starts from Rocker's base image, which already includes R and the tidyverse \citep{Wickham2019}. Its address is \code{ghcr.io/rocker-org/devcontainer/tidyverse:4.6}. The first part, \code{ghcr.io}, is the GitHub Container Registry, where GitHub stores published images. Next come \code{rocker-org}, the GitHub account that owns the base image, and \code{devcontainer/tidyverse}, the image name. The last part, \code{4.6}, is the version tag. Docker reads this address as the image's name and downloads the image from the registry. Our image has the address \code{ghcr.io/ppbds/devcontainer:1.1.8}. GitHub ignores capitalization in account names, so \code{ppbds} in this address and PPBDS elsewhere in this article name the same organization. The image name is \code{devcontainer}, singular, while the repository that builds it is \code{PPBDS/devcontainers}, plural. Figure~\ref{fig:f15} shows how the \code{Dockerfile} turns the base image into our image.

After the base image, the \code{Dockerfile} gives the instructions that add system libraries, R and Python packages, and command-line tools. Docker follows these instructions to produce our image. The \code{Dockerfile} also records the versions and sources used in the build. A Git tag is a readable name, such as \code{v1.1.8}, that points to one commit. Each released image is built from a tagged commit and published under the matching version tag, such as \code{1.1.8}. Every Codespace whose \code{devcontainer.json} specifies that version runs the image built from that commit. Codespaces never read the \code{Dockerfile}. They use only the finished image.

A digest is an identifier computed from the image's contents. The following are three of the first four instructions of our \code{Dockerfile}, with the digest abbreviated:

\medskip\noindent\begin{minipage}{\linewidth}
\begin{verbatim}
FROM ghcr.io/rocker-org/devcontainer/tidyverse:4.6@sha256:3a9ecbed...
ARG P3M_SNAPSHOT=2026-10-03
ARG QUARTO_VERSION=1.10.18
\end{verbatim}
\end{minipage}\medskip

\noindent Pinning the base image by digest keeps our build on the same image even if its maintainers update the tag. The snapshot date fixes which R package versions are installed from Posit Package Manager \citep{Posit2026}, which keeps dated snapshots of the Comprehensive R Archive Network \citep{CRAN2026}, the main repository of R packages. Each snapshot is a copy of CRAN on a given date. Our \code{Dockerfile} specifies this date in the \code{P3M\_SNAPSHOT} build argument, a value that the \code{Dockerfile} reads at build time. This allows future rebuilds to install the same R package versions. \code{QUARTO\_VERSION} pins the Quarto version in the same way. Comments throughout the \code{Dockerfile} explain each instruction.

Pinning involves a trade-off. A pinned version stays the same for the whole semester, so code that runs at the start of a course still runs at the end. The pinned version also misses bug fixes and security updates released after the pin. The newest version brings those fixes but can break working code mid-semester. We choose stability and pin.

GitHub Actions \citep{GitHubActions} is a GitHub service that runs automated processes, called workflows, when specific activity occurs in a repository, such as a push. The image is built through a workflow that starts when changes are pushed to the default branch or when a version tag is pushed. The workflow then pushes the resulting image to the GitHub Container Registry. Build arguments also specify the versions of Node.js, Quarto, the R console, and four of the five AI CLIs.

The build also includes tests that check package loading, model fitting and sampling, the versions reported by the AI CLIs, and the R minor version. The resulting image is 4.6 GB and is available from the GitHub Container Registry. Building the image is slow. Students avoid this wait because every Codespace already starts from the finished image.

\begin{figure}[H]
  \centering
  \includegraphics[height=0.45\textheight]{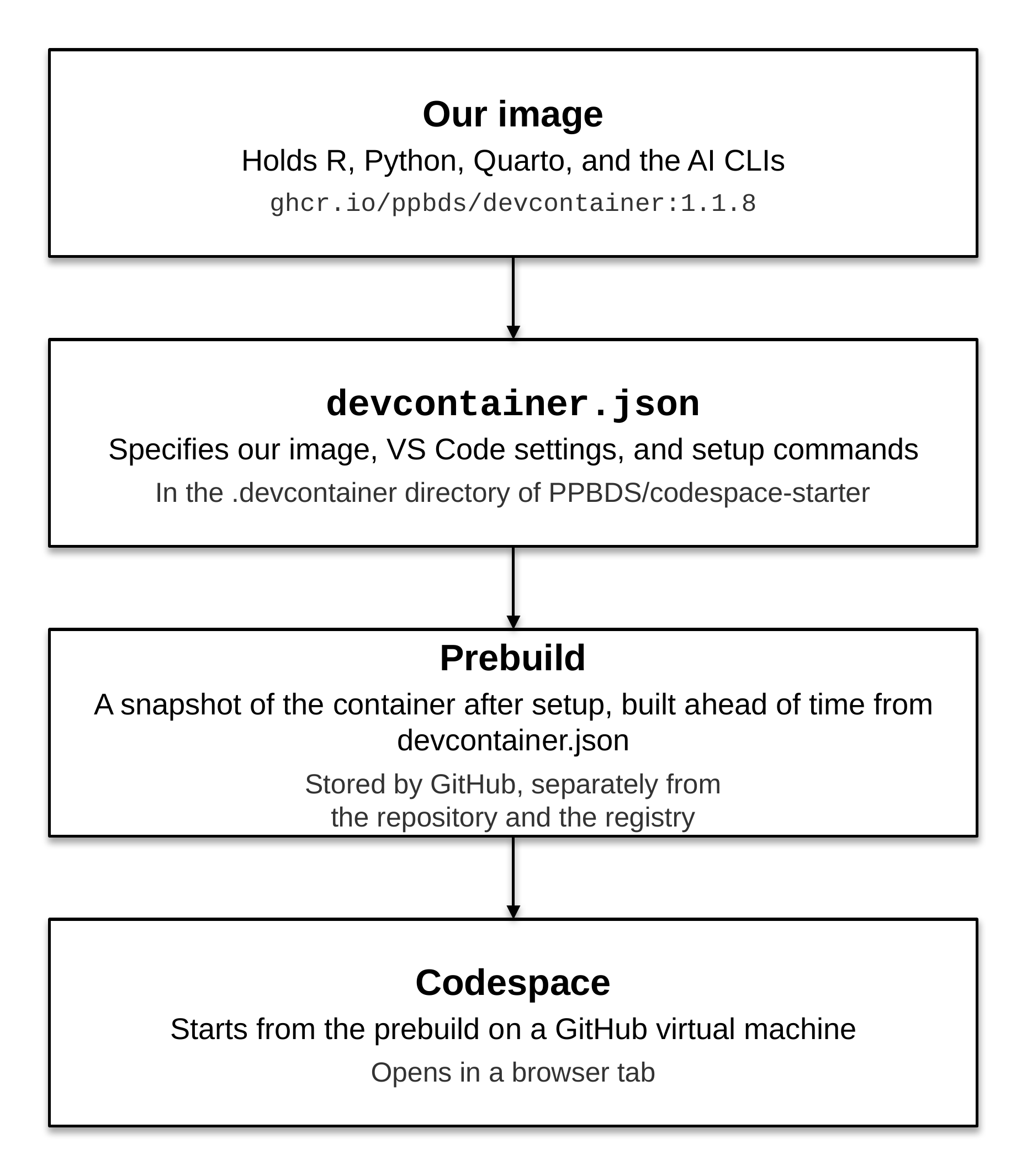}
  \caption{How a Codespace starts from our image. \code{devcontainer.json} in \code{codespace-starter} specifies our image. Ahead of time, GitHub uses this file to build a prebuild, a snapshot of the container taken after the image is pulled and the setup commands have run. It stores the prebuild separately from the repository and the registry and starts each new Codespace from it. The Data Availability Statement links to the version described in this article.}\label{fig:f16}
\end{figure}

The registry keeps earlier versions of an image alongside the newest one, so a course can stay on one version while newer ones appear. Our image stays available until the PPBDS organization deletes it. The Rocker project decides how long the base image remains in the registry. Figure~\ref{fig:f16} shows how a Codespace starts from our image.

Our \code{devcontainer.json} is in the \code{.devcontainer} directory of \code{codespace-starter}. Its format comes from the Development Containers specification \citep{DevContainers2026}, which is an open standard for describing a development container within a repository. Our file specifies the image, VS Code extensions and settings, and commands to run when the container is created. The environment depends on GitHub for the compute, the student accounts, and the hosting of the repositories. So far, it has only been run on GitHub. In principle, since VS Code also reads this file when running containers on local Docker installations, the same configuration can be run outside Codespaces.

\code{devcontainer.json} uses a different format from the \code{Dockerfile}, but its \code{image} line does the same job as the \code{FROM} line. It sets the image that GitHub uses to create the Codespace:

\begin{verbatim}
"image": "ghcr.io/ppbds/devcontainer:1.1.8",
\end{verbatim}

\noindent The rest of \code{devcontainer.json} mostly sets default VS Code settings. Comments in the file explain each setting.

The registry stores the image and distributes it when GitHub requests it. The \code{devcontainer.json} file in \code{codespace-starter} specifies exactly one image version. To set up a Codespace, GitHub pulls that image, starts a container from it, and applies the VS Code settings and extensions from the file. Finally, VS Code opens in the browser. The first terminal prints the welcome banner.

Just as the image is built ahead of time from the \code{Dockerfile}, GitHub can complete these setup steps ahead of time from \code{devcontainer.json}. The result is a prebuild, a snapshot of the container taken after the image is pulled and the setup commands have run. When a student creates a Codespace, GitHub starts it from the latest finished prebuild, so the launch is fast. A change to \code{devcontainer.json} therefore reaches students only after GitHub finishes a new prebuild. GitHub stores the prebuild separately from the repository and the registry but ties it to the repository it was configured for. For this reason, students launch a Codespace directly from \code{codespace-starter} instead of from a fork, which is a copy of the repository under their own account. After a student launches a Codespace, the command \code{connect-repo} connects it to a repository for her work and opens that repository as a folder in the container.

Prebuilds can go stale without warning. A prebuild is updated only when its GitHub Actions workflow run succeeds \citep{GitHubCodespaces}. We recommend that instructors confirm a successful prebuild after every change to \code{codespace-starter}.

\section{Using AI}\label{sec:s5}

Before the course starts, the instructor decides how her students will get access to an AI. She might choose an open-source model, a single service for the whole class, accounts that the school provides, or the accounts students already have. Students then sign in to that AI or supply an application programming interface (API) key, a code that identifies the account making the requests.

Besides VS Code and its extensions, the image includes five AI CLIs, which are client programs that run in the student's terminal and pass the student's requests to the vendors' servers. The CLIs in the image are Claude Code from Anthropic \citep{Anthropic2026}, Codex CLI from OpenAI \citep{OpenAI2026}, Antigravity CLI from Google \citep{Google2026}, Grok Build from SpaceX Super Intelligence \citep{SpaceXAI2026}, and Aider \citep{Gauthier2026}. Because all five are already installed, students can start whichever AI they have access to right away and switch between them without leaving the environment. This way, the course stays independent of any one AI vendor. Once started, each AI CLI can read and edit files and run commands.

GitHub Copilot, introduced in Section~\ref{sec:s3}, is a sixth AI. It requires no addition to our image and runs under the GitHub account used to launch the Codespace. Students therefore need no separate sign-in or API key, so GitHub Copilot is ready to use as soon as the Codespace opens, whereas each of the five CLIs requires a sign-in or an API key first. Currently, students verified through GitHub Education can use the GitHub Copilot Student plan for free \citep{GitHubCopilotPlans}.

Inside the container, students sign in to the AI they use. They can store an API key as a Codespaces secret in their GitHub settings. GitHub then supplies the key as an environment variable, a named value that programs can read, to any Codespace launched from a repository with access to the secret.

Once a student has started an AI's CLI and signed in, the instruction file \code{AGENTS.md} guides how it works with the student. \code{AGENTS.md}, kept in the \code{.devcontainer} directory of \code{codespace-starter}, is a plain text file of instructions that supported AI clients read when they start working in a folder that contains it. The command \code{connect-repo} copies the file into students' repositories so that it is already there before they run any AI.

The file contains rules for how an AI should work with a beginner. The AI must take small steps and narrate them as they happen. The AI also has to give a sentence or two of commentary every ten seconds and pause around once a minute to ask whether to continue. We ask for small, narrated steps because beginners have limited working memory \citep{Sweller1988}. Before proposing a fix, the AI must find out what students ran and what they saw. The fix must then be as small as possible yet still solve the problem. Other rules set what the AI may do without asking, including running \code{bash}, \code{quarto}, \code{git}, R, and Python commands. The AI must stop before installing anything and show the command to the student along with an explanation of why. The AI may never force-push, rewrite history, delete files it did not create, or change the version control configuration. The course's copy of the file is kept in \code{codespace-starter}, where only the instructor can change it through commits. The copy that \code{connect-repo} creates in each student's repository belongs to the student, who can open, edit, or delete it.

Even with these rules, giving an AI permission to run commands creates security risks. For example, indirect prompt injection can occur when a data file that someone else adds to the repository contains instructions directed at the AI \citep{Greshake2023}. In addition, the student's GitHub and AI accounts may be put at risk if information is leaked. The AI sign-in information is saved in the student's Codespace. Even though the container does not hold institutional credentials, such as campus sign-ons or shared accounts, the student's GitHub token and AI API keys are still in it. We thus recommend that instructors ensure students understand what an AI has access to and the potential risks involved.

\section{Using Our Infrastructure}\label{sec:s6}

\begin{figure}[H]
  \centering
  \includegraphics[height=0.45\textheight]{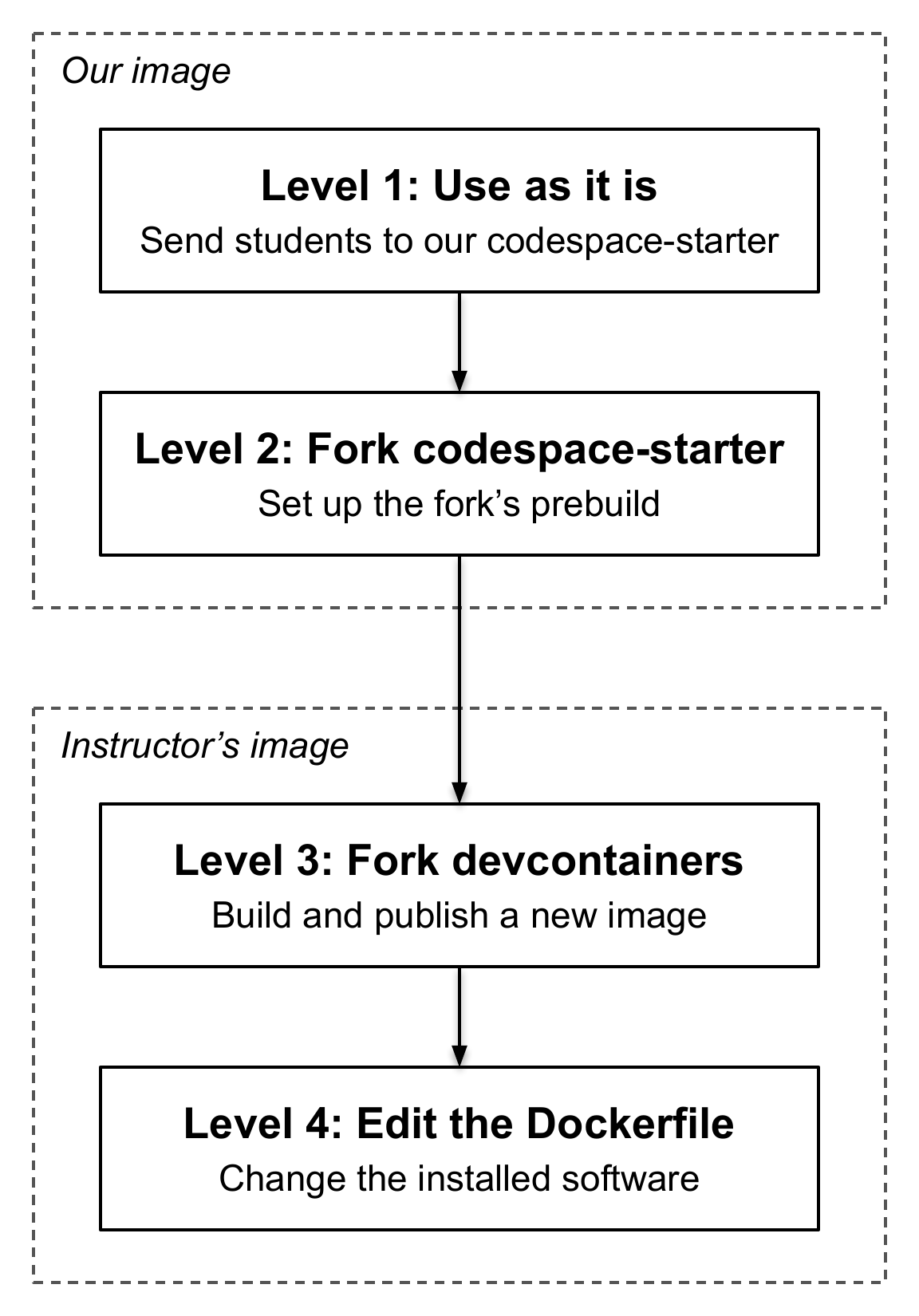}
  \caption{The four levels at which an instructor can adopt our infrastructure. At levels 1 and 2, Codespaces use our image. At levels 3 and 4, the instructor builds and publishes an image from a fork of \code{PPBDS/devcontainers}.}\label{fig:f17}
\end{figure}

An instructor can use our infrastructure by adopting it at one of four levels, which Figure~\ref{fig:f17} summarizes. Her choice depends on three factors: how comfortable she is with the underlying technology, how much she trusts the PPBDS project to keep its repositories and image available, and how much control she wants over her students' environment.

At the first level, an instructor can use our infrastructure as it is. She can direct her students to the \code{codespace-starter} repository on GitHub, where they launch a Codespace. These Codespaces are the same as the ones our students use, and the instructor sets up nothing. This level suits an instructor who is comfortable with our software choices and confident that our repositories and image will stay available.

At the second level, an instructor who does not want to depend on our \code{codespace-starter} repository can fork it into his own GitHub account. Edits to the fork stay separate from the original. In the fork, the instructor can also edit \code{AGENTS.md}, which sets how the AI works with his students. Prebuilds stay with the repository they were configured for, so the instructor must also set up a prebuild in the fork's settings. To set one up, the instructor can open the fork's ``Settings,'' select ``Codespaces,'' click ``Set up prebuild,'' choose the \code{main} branch and the \code{devcontainer.json} configuration file, and click ``Create.'' GitHub Actions then builds the prebuild and, by default, rebuilds it after every push to that branch \citep{GitHubCodespaces}. Prebuilds count against the account's Codespaces storage, so once the free allowance is used, GitHub either charges the payment method on file or, if the account has no payment method, blocks further usage.

At the third level, an instructor who also does not want to depend on our image, \code{ghcr.io/ppbds/devcontainer}, can fork \code{PPBDS/devcontainers}, the repository that holds the \code{Dockerfile} and its build workflow. In that fork, she can change the image name in \code{.github/workflows/build.yml} from \code{ppbds/devcontainer} to one under her own account, enable GitHub Actions, and push a version tag such as \code{v1.0.0}. The workflow then builds the image and publishes it to the GitHub Container Registry. Finally, she can make the image public so that students' Codespaces can pull it, and change the image line in the \code{devcontainer.json} of her \code{codespace-starter} fork to the new name and version. Her environment then no longer depends on anything we host.

At the fourth level, an instructor who prefers different software, or different versions of the same software, can edit the \code{Dockerfile} in his fork of \code{PPBDS/devcontainers}. For example, he can switch to another version of Quarto or add Jupyter and then push a new version tag. Once the workflow builds the new image, he can update the version in \code{devcontainer.json} to match.

At levels 3 and 4, we recommend that the instructor make these changes with an AI CLI. She can give the AI links to github.com/PPBDS/codespace-starter and github.com/PPBDS/devcontainers along with a prompt such as ``Fork both repositories to my account. Change the image name so that my Codespaces use an image built under my account. Explain each change before you make it.'' She then reviews the AI's work before using it with students.

Students launch Codespaces under their own GitHub accounts, so any compute is billed to them unless their institution covers the cost. Currently, though, GitHub provides a monthly allowance for personal accounts. If an account has no payment method on file, GitHub blocks usage once the allowance is used up, so no charges are incurred. Verified students receive free Codespaces use of up to 180 core hours per month, more than a free personal account includes \citep{GitHubEducation,GitHubCodespaces}. Because these types of terms are subject to change, instructors should always check the latest ones.

We use Codespaces in our own introductory data science course at New College of Florida, taken by about 80 students per term. Codespaces are used for homework, in-class activities, and projects that span several sessions. For homework, students start a Codespace, open the assignment, and work through its exercises before submitting their work.

At the start of each class session, students create a new Codespace from \code{codespace-starter}, connect it to a new repository named for the day's topic, and start Antigravity. The activity for the day takes place in that Codespace. For example, in one class session, students have the AI write a Python script that downloads data from public websites. Students then continue with the usual workflow of cleaning data, calculating summary statistics, and creating graphs using AI. The entire class can perform the same activity because everyone has the same environment, regardless of the quality of their computers.

Each of these Codespaces stays available until it is deleted. By default, GitHub deletes a stopped Codespace automatically after 30 days without use \citep{GitHubCodespaces}. A student can therefore reopen a Codespace from an earlier class session and continue working in it, or use the same Codespace for a final project spanning several weeks. We recommend that students regularly push their work to GitHub, since a Codespace can still fail or be deleted. This way, if a student loses his Codespace, he can create a new one, connect it to his repository, and pick up his work from where he left off.

\section{Conclusion}\label{sec:s7}

Our environment lets students do data science with AI in the browser via GitHub Codespaces. Students work in a Codespace with R, Quarto, Python, Git, VS Code, and five AI CLIs installed and save their work to their own repositories. The \code{Dockerfile} and \code{devcontainer.json} specify the environment, while the instruction file \code{AGENTS.md} specifies how the AI works with students. Instructors who fork \code{codespace-starter} can edit \code{AGENTS.md} to set how the AI behaves in their courses.

All computation other than the AI models runs on GitHub's hardware, and any Codespace that uses the same image tag runs the same image. Students can thus run the same software on any device, whatever its age or type. They install nothing on their own computers and need only an internet connection, a browser, a GitHub account, and an account or API key for the AI that they use. The instructor needs no server of her own.

As AI writes more of the code in data science, the work of data scientists is shifting from typing code to using AI to produce code and checking the results. Dahl, Söderström, McKinney, and Wickham all attest to this shift. Data science courses should change how they teach to prepare students for that work. With an AI writing the code, a course can spend less time on the mechanics of coding and more on the core principles of analysis. In a few years, almost no data scientists will write any code. Isn't this the world we should be preparing our students for?

\section*{Author Contributions}

Contributions are stated using the Contributor Roles Taxonomy (CRediT). Sophie Zhu: conceptualization, methodology, software, resources, investigation, writing -- original draft, writing -- review and editing. David Kane: conceptualization, methodology, software, resources, investigation, writing -- review and editing, supervision, project administration.

\section*{Funding}

The authors received no funding for the work reported in this article.

\section*{Ethical Standards}

This article reports no research involving human subjects. No data were collected from students, and no student work is described or analyzed.

\section*{Disclosure Statement}

The authors report that there are no competing interests to declare and no financial relationship with any provider named in this article.

\section*{Declaration of Generative AI Use}

Claude Opus 5.5 (Anthropic) was used as a writing-support tool. It suggested edits to the phrasing and grammar of author-written text and helped format the manuscript. The authors reviewed all suggestions and accept full responsibility for the manuscript.

\section*{Data Availability Statement}

All files described in this article are public. The \code{codespace-starter} repository, containing \code{devcontainer.json}, the connection script, the welcome script, the AI instruction file, and the student workflow guide, is at \url{https://github.com/PPBDS/codespace-starter}. The version described in this article, which uses image 1.1.8, is commit db8aebf at \url{https://github.com/PPBDS/codespace-starter/tree/db8aebf93948116c39119f0ae0ea5c335cf3e2fd}. The \code{Dockerfile} and its build workflow are at \url{https://github.com/PPBDS/devcontainers}, and the version that built image 1.1.8 is tag \code{v1.1.8} at \url{https://github.com/PPBDS/devcontainers/tree/v1.1.8}. Our image is published in the GitHub Container Registry as \code{ghcr.io/ppbds/devcontainer}, and the version described here is \code{ghcr.io/ppbds/devcontainer:1.1.8}.

The screenshots and descriptions in this article correspond to the \code{codespace-starter} repository as of 5 October 2026, with version 1.1.8 of our image.

No dataset underlies this article.

\bibliography{references}

\end{document}